# Surface Engineering of Layered Indium(I) Iodide for Enhanced Ambient Stability and Light Emission

Abdulsalam Aji Suleiman[1,2], Mustafa Inanc[3], Mukhtar Adam Lawan[4], Ibrahim Garba Buba[5], Ahlam Farhan[6], Zeynep Öztürk[6], Mustafa Fatih Genisel[6], Aydan Yeltik[3]

[1]Department of Engineering Fundamental Sciences, Sivas University of Science and Technology, Sivas 58000, Türkiye

[2]Sivas Cumhuriyet University Nanophotonics Application and Research Center-CÜNAM, Sivas 58140, Türkiye

[3]Department of Material Science and Nanotechnology Engineering, TOBB University of Economics and Technology, Ankara 06560, Türkiye

[4]Leverhulme Research Center for Functional Materials Design, Materials Innovation Factory, University of Liverpool, 51 Oxford Street, Liverpool L7 3NY, United Kingdom

[5]Xalcoh AI, 35000 Rennes, France

[6]Synchrotron-light for Experimental Science and Applications in the Middle East (SESAME), Allan 19252, Jordan

Corresponding author's email address: suleiman@sivas.edu.tr; ayeltik@etu.edu.tr

# ABSTRACT

The ambient instability of indium(I) iodide (InI) poses a major challenge to its development as an optoelectronic semiconductor. Here, we demonstrate that a simple postdeposition treatment with lithium bis(trifluoromethanesulfonyl)imide (LiTFSI) substantially improves the ambient stability and photoluminescence of InI films. Following 12 days of ambient exposure, LiTFSI-treated films retain their characteristic orthorhombic diffraction peaks, whereas those of untreated films become indistinguishable from the background. Treatment induces binding energy shifts of up to 0.50 and 0.69 eV in the In $3d_{5/2}$ and I $3d_{5/2}$ core levels, respectively, and suppresses the development of infrared absorption bands near 955 and 1590 $cm^{-1}$ associated with ambient exposure. X-ray absorption spectroscopy further reveals that the preservation of crystalline order accompanies changes in the local coordination environment. Remarkably, treatment with 0.04 M LiTFSI enhances the integrated photoluminescence by approximately 6.6-fold. First-principles calculations reveal energetically favorable LiTFSI adsorption on pristine and defective InI(010) surfaces and predict an increase in the surface work function of 0.54-0.84 eV through ion-pair adsorption. These results establish surface chemical modification as an effective strategy for extending the ambient stability of InI while enhancing its light emission, facilitating its handling and subsequent integration into optoelectronic devices.

# INTRODUCTION

Indium(I) iodide (InI) is a layered semiconductor that combines an optical band gap of approximately 2.0 eV with an orthorhombic crystal structure and a stereochemically active $In^{+}$ $5s^2$ lone pair.[1-3] Its optical and electronic properties have been investigated from bulk crystals to the few-layer limit,[4, 5] stimulating interest in InI for thin-film photovoltaics and visible-light photodetection.[3, 6, 7] We previously demonstrated the growth of single-crystalline InI flakes as thin as 8 nm by space-confined physical vapor deposition and realized photodetectors with an on/off ratio of $10^4$ and a specific detectivity of $4.2 \times 10^{12}$ Jones.[6] In polycrystalline InI films, the pronounced dependence of the photoresponse on the direction of carrier transport further underscores the importance of crystallographic orientation in determining device performance.[7] An equally important consideration for the development of InI optoelectronics is the preservation of its structural and electronic properties during processing and exposure to ambient air. The environmental stability of InI is intimately related to the chemistry of monovalent indium. Although crystalline InI is relatively stable in dry air, prolonged exposure to atmospheric oxygen and moisture can induce surface oxidation and subsequent hydrolysis.[1] Dunlap-Shohl et al. detected oxygen in evaporated InI films even when the films were transferred to the X-ray photoelectron spectrometer without intentional exposure to air. They further proposed that the susceptibility of InI to oxygen incorporation depends on the crystallographic planes exposed at the film surface.[3] The electronic consequences of changes in surface stoichiometry are particularly relevant to InI. The depth of a halogen-vacancy level depends on the host crystal,[8] and first-principles calculations identify iodine vacancies in bulk InI as deep electron traps.[9] Indium interstitials have also been predicted to act as recombination centers and deep hole traps.[10] In films assembled from particle dispersions, exposed grain surfaces and interparticle boundaries provide additional sites for interactions with the surrounding atmosphere. Adsorbates can alter the work function through changes in the surface dipole,[11] and ionic treatments have been shown to modify the stability of other halide films under humid conditions.[12] Chemical modification of exposed grains therefore offers a potential means of controlling both the environmental stability and electronic properties of InI. Lithium bis(trifluoromethanesulfonyl)imide (LiTFSI) has emerged as an effective chemical treatment for modifying the electronic and optical properties of low-dimensional semiconductors. Li et al. demonstrated that stable cation adsorption, facilitated by the weakly coordinating $TFSI^-$ counteranion, substantially enhances the photoluminescence (PL) of monolayer $MoS_2$ and $WS_2$.[13] Sulfur vacancies in these materials can trap excitons, making the initial defect population an important consideration in interpreting the optical response to treatment.[14] In our previous work, we found that the optical response of chemical vapor-deposited $MoS_2$ to LiTFSI treatment depended strongly on the growth conditions. Whereas treatment reduced the PL intensity of continuous monolayer films, it markedly enhanced the emission of flakes grown under sulfur-deficient conditions.[15] The role of LiTFSI extends beyond the modification of optical emission. In mixed Sn-Pb iodide perovskites, Yun et al. demonstrated that the preferential accumulation of $TFSI^-$ at the film surface and the incorporation of $Li^+$ into the bulk were accompanied by reduced carrier recombination and slower oxidation of $Sn^{2+}$.[16] Conversely, the hygroscopic character of LiTFSI can accelerate moisture-induced degradation when incorporated into organic hole-transport layers.[17] For InI, the question is whether ionic surface modification can retard ambient degradation and how the resulting changes in surface electronic structure influence optical emission.

Here, we demonstrate that postdeposition treatment with LiTFSI in anhydrous methanol substantially improves the ambient stability and photoluminescence of InI films. Films treated with 0.02 and 0.04 M LiTFSI retain the characteristic diffraction peaks of orthorhombic InI after 12 days of ambient exposure, by which time these reflections are no longer resolved in untreated films. Complementary X-ray photoelectron, Fourier transform infrared, and X-ray absorption spectroscopies reveal treatment-induced changes in the surface electronic structure, attenuated development of vibrational signatures associated with ambient exposure, and continued evolution of the local chemical environment. Concurrently, treatment with 0.04 M LiTFSI produces an approximately 6.6-fold enhancement in integrated PL intensity. Density functional theory calculations reveal favorable LiTFSI adsorption on pristine and defective InI(010) surfaces and predict substantial increases in the surface work function, while the occupied iodine-vacancy state persists upon adsorption. These findings distinguish the modification of surface electrostatics from the elimination of vacancy-derived electronic states and establish a practical chemical approach to extending the ambient stability of InI films while enhancing their optical emission.

## RESULTS AND DISCUSSION

We prepared InI films by drop-casting a dispersion of InI particles in anhydrous methanol. Under Ar, we immersed the films in 0.02 or 0.04 M LiTFSI in anhydrous methanol for 2 h, rinsed them with anhydrous methanol, and dried them at 50 °C for 15 min. We then stored the treated and untreated films in ambient air and examined them after 1, 4, and 12 days.In orthorhombic InI (space group *Cmcm*), the In–I sheets stack along the b axis (Figure 1a).[1, 18, 19] The (010) plane lies parallel to these sheets. In the calculated adsorption geometry on InI(010) (Figure 1b), $Li^+$ coordinates to a surface iodide and to sulfonyl oxygen atoms of $TFSI^-$. This geometry provides a possible binding site for the ion pair even on a vacancy-free surface. Scanning electron microscopy (SEM) revealed differences in grain shape and packing as early as day 1 (Figure 1c-e). We therefore compared each film with its own day 1 morphology. In untreated InI (Figure 1c), individual grains were readily distinguishable within aggregates on day 1. Compact regions appeared alongside more open aggregates by day 4, and a fine surface texture obscured most grain boundaries by day 12. At the same time point, the film treated with 0.02 M LiTFSI still exhibited open aggregates with clearly discernible grains (Figure 1d). Elongated grains remained distinct in the 0.04 M film (Figure 1e). To establish whether these changes in morphology coincided with a loss of crystalline order, we recorded X-ray diffraction (XRD) patterns over the same period. On day 1, all three films exhibited the (111), (040), and (131) reflections of orthorhombic InI at $2\theta \approx 27°$, 28°, and 34°, respectively (Figure 1f–h).[3, 18] The (040) reflection probes periodicity normal to the sheets ($d_{040} = b/4 \approx 3.20$ Å for bulk InI),[1] whereas the (111) scattering vector also has an in-plane component. In untreated InI, the (111) and (040) reflections remained discernible on day 4 despite the changes in grain morphology. By day 12, neither reflection could be resolved above the background (Figure 1f). In both treated films, these reflections were prominent on day 4 and remained detectable on day 12, although their intensities had decreased (Figure 1g,h). Preferred orientation can substantially alter relative peak intensities in InI films,[3, 7, 20] so peak heights alone cannot establish which concentration preserved a larger crystalline fraction. At both concentrations, LiTFSI treatment delayed the loss of crystalline order in air, with the (111) and (040) reflections still detectable after 12 days in films that retained distinct grain aggregates.

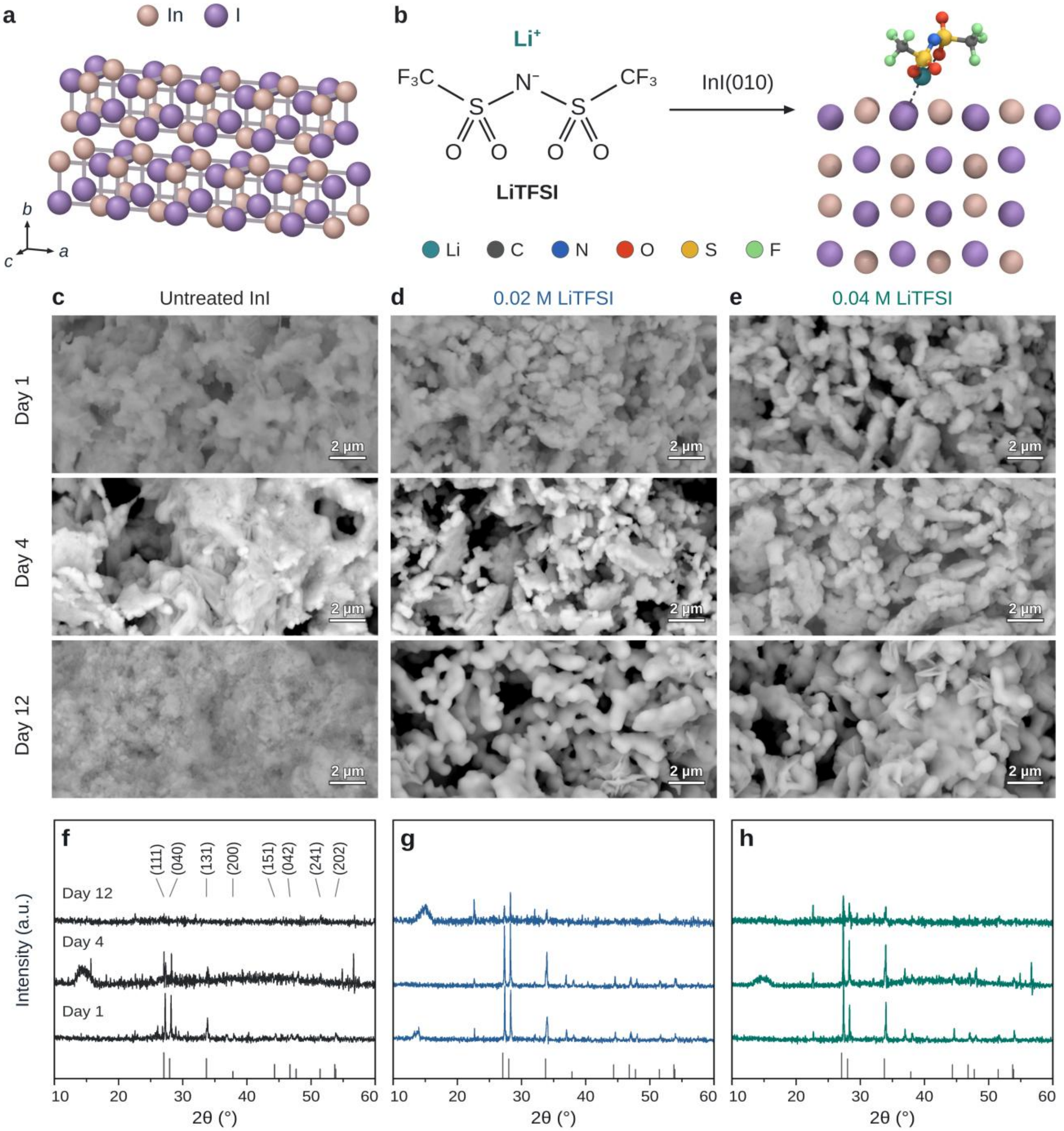

**Figure 1.** (a) Crystal structure of orthorhombic InI. (b) LiTFSI and a calculated adsorption geometry on InI(010). (c-e) SEM images and (f-h) XRD patterns of untreated InI (c, f) and films treated with 0.02 M (d, g) or 0.04 M (e, h) LiTFSI after 1, 4, and 12 days stored in ambient conditions.

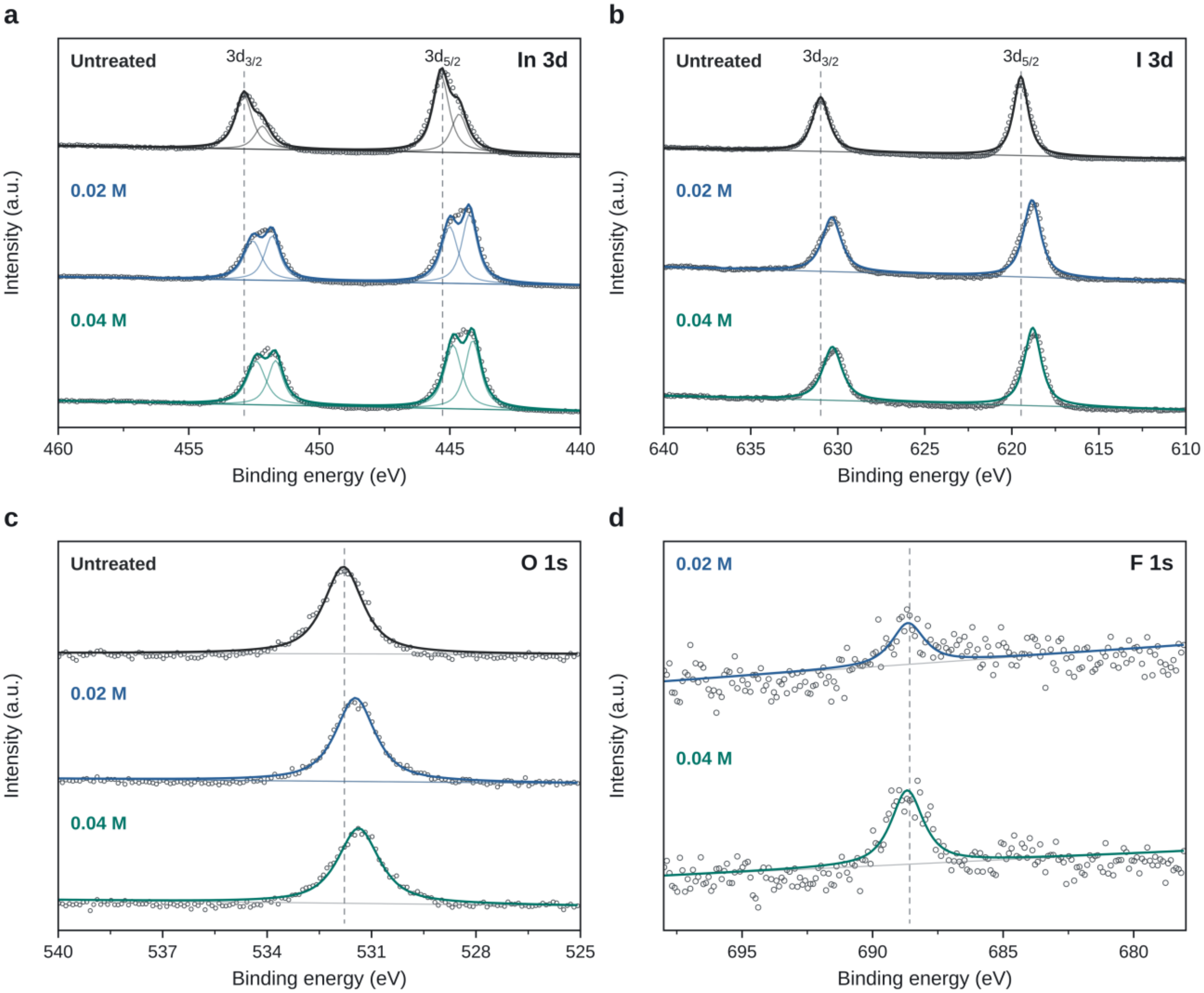

**Figure 2.** High-resolution XPS spectra of (a) In 3d, (b) I 3d, and (c) O 1s for untreated InI and films treated with 0.02 or 0.04 M LiTFSI before ambient exposure. (d) F 1s spectra of the two treated films.

To determine whether their surfaces already differed before ambient storage, we examined untreated and LiTFSI-treated films by X-ray photoelectron spectroscopy (XPS) (Figure 2). The most pronounced change in the In 3d spectrum occurs in the relative intensities of features already present in untreated InI (Figure 2a). In the untreated film, the In $3d_{5/2}$ envelope is dominated by the component at 445.28 eV, with a weaker shoulder at 444.68 eV. After treatment, the lower binding energy component becomes comparable in height to the higher binding energy component in both spin-orbit branches. The separation of the two fitted $3d_{5/2}$ components remains 0.6-0.7 eV. A similar separation occurs even in reference spectra of $In_2O_3$, where both components arise from a single nominal indium oxidation state.[21] The change in line shape therefore cannot, by itself, be interpreted as a change in the In(I)/In(III) ratio. The I 3d doublet, by comparison, shifts almost rigidly (Figure 2b). At both concentrations, the I $3d_{5/2}$ peak shifts from 619.47 to 618.78 eV and the I $3d_{3/2}$ peak from 630.98 to 630.28 eV. A uniform electrostatic potential would shift all core levels equally without changing their line shapes.[22] Such a shift could account for part of the decrease in binding energy, but it cannot explain the redistribution of In 3d intensity. One possible origin of the enhanced low-binding-energy shoulder is more effective screening of the In 3d core hole. Electronic relaxation stabilizes the photoionized state and lowers the measured binding energy.[21] Changes in local coordination or differential charging could also modify the envelope.[21, 22] The O 1s peak closely follows the higher-binding-energy In $3d_{5/2}$ component (Figure 2c). Its binding energy decreases from 531.78 to 531.48 and 531.38 eV, while the higher binding energy In $3d_{5/2}$ component moves from 445.28 to 444.98 and 444.78 eV for untreated, 0.02 M, and 0.04 M films, respectively. Subtracting the two energies for each film cancels a uniform charging offset.[22] The resulting separations of 86.5, 86.5, and 86.6 eV closely match the 86.5 eV separation calculated from reference values for $In(OH)_3$ (531.2 and 444.7 eV).[21] The agreement is consistent with a contribution from hydroxylated indium sites already present in untreated InI. It also explains why the O 1s shift alone is weak evidence for a change in oxygen speciation. Hydroxyls can also form by dissociative adsorption of water on indium oxide surfaces,[23] so the energy separation does not uniquely identify a discrete $In(OH)_3$ phase. Unlike oxygen, fluorine is absent from both InI and the rinse solvent. The F 1s peaks at 688.58 and 688.68 eV after treatment with 0.02 and 0.04 M LiTFSI, respectively (Figure 2d), are consistent with the C–F bonds of TFSI-derived $CF_3$ groups.[24] Fluorinated species thus remain at the surface after rinsing (see the XPS survey spectra in Figure S1). This retention is consistent with adsorption at the grain surface, although F 1s alone cannot distinguish intact $TFSI^-$ from fragments that retain $CF_3$ groups. We repeated the XPS measurements after 4 days in ambient air, when all three films still exhibited the (111) and (040) reflections (Figure 1f-h). This comparison probes changes in surface chemistry before the loss of detectable crystalline InI in the untreated film. Figure S2 presents the deconvoluted spectra, and Supporting Note 1 compares them with the corresponding spectra acquired before ambient exposure.

The O 1s signal was present in all three films before aging (Figure 2c), leaving open the question of whether LiTFSI treatment affects subsequent water uptake or the formation of oxygen-containing species in air. We followed the vibrational response of untreated and treated films by Fourier transform infrared (FTIR) spectroscopy before and after 4 days of ambient storage. On day 0, neither treated film reproduces the distinct band pattern of the LiTFSI reference (Figure 3a), including the C–F and asymmetric $SO_2$ stretching bands expected near 1190 and 1355 $cm^{-1}$, respectively.[25] This observation is compatible with the F 1s signal detected after rinsing (Figure 2d). XPS preferentially samples the near-surface region, whereas the infrared beam traverses the film. A small surface population of fluorinated species could therefore yield a detectable F 1s signal even if the corresponding vibrational bands are too weak to resolve in transmission. After 4 days in air, the untreated film develops a shallow transmittance minimum near 955 $cm^{-1}$ (Figure 3b, black trace). Neither of the treated films shows a comparable local minimum. The separate untreated sample stored at ambient conditions exhibits a much deeper minimum near 955 $cm^{-1}$, a broad feature near 1590 $cm^{-1}$, and a pronounced decrease in transmittance across 3000-3500 $cm^{-1}$. The latter two features are less distinct in the black trace. The broad absorption at 3000-3500 $cm^{-1}$ is consistent with O–H stretching in hydrogen-bonded water or surface hydroxyl groups. Molecular water also has an H–O–H bending mode, which shifts from approximately 1590 $cm^{-1}$ in the gas phase to 1650 $cm^{-1}$ in liquid water as hydrogen bonding strengthens.[26] Verma et al. likewise found that the local ionic environment affects the water bands in aqueous LiTFSI.[27] The low bending frequency makes it unlikely that a single population of strongly hydrogen-bonded water accounts for both features. Surface hydroxyls could contribute to the broad O–H envelope without contributing an H–O–H bending mode. For comparison, crystalline $In(OH)_3$ exhibits a strong O–H deformation band near 1150 $cm^{-1}$.[28] The 955 $cm^{-1}$ feature consequently provides no independent confirmation of a crystalline hydroxide phase. Xie et al. assigned a band near 955 $cm^{-1}$ to O–O stretching of end-on adsorbed $O_2$ at indium sites during photocatalytic oxygen reduction.[29] In this picture, electron donation into the $O_2$ $\pi^*$ orbitals lowers the O–O bond order and hence the stretching frequency. The indium coordination and illumination conditions in that study differ from those of InI stored in air. The frequency match alone cannot establish $O_2$ activation on InI. The suppression of this band in both LiTFSI-treated films suggests that the treatment limits InI interactions with atmospheric species during the early stages of ambient exposure.

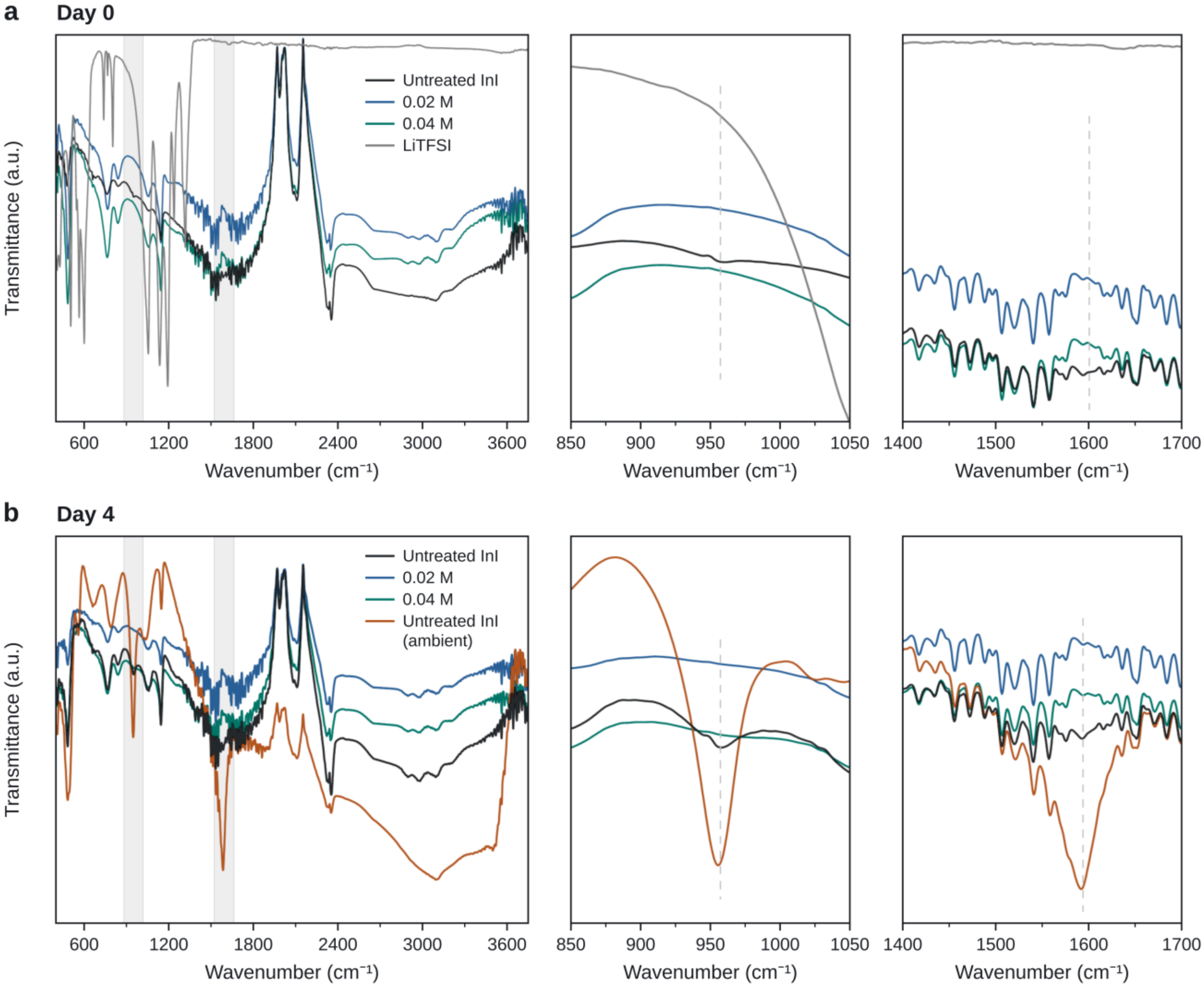

**Figure 3.** FTIR spectra of untreated InI and films treated with 0.02 or 0.04 M LiTFSI (a) before and (b) after 4 days of ambient storage. The gray trace in (a) is the LiTFSI reference. The orange trace in (b) is an untreated InI reference stored in ambient air for 4 days. The expanded regions show 850-1050 and 1400-1700 $cm^{-1}$.

To determine whether the weaker infrared response near 955 $cm^{-1}$ in LiTFSI-treated InI (Figure 3b) was accompanied by changes at indium sites, we examined the In $M_{4,5}$ and O K edges by soft X-ray absorption spectroscopy (XAS). The In $M_{4,5}$ spectra of the 0.02 and 0.04 M films stored under inert conditions show two sharp resonances at 445.6 and 452.8 eV in total fluorescence yield (TFY) (Figure 4a). These resonances originate from the spin-orbit split In $3d_{5/2}$ ($M_5$) and $3d_{3/2}$ ($M_4$) core levels, respectively. The low-lying conduction bands of orthorhombic InI have substantial In 5p character,[30] which makes these states accessible through dipole-allowed 3d → 5p transitions. The untreated film exhibits a broad, two-step rise over the same energy range. The distinction between the films thus lies primarily in how strongly absorption is concentrated near the two thresholds. Unlike the In 3d binding energies measured by XPS, the XAS resonance energies depend on both the initial core level and the final state containing the excited electron and the core hole.[31] We compared films treated at 0.04 M after storage under inert conditions and in ambient air (Figure 4b). After 5 days in air, both maxima remain near 445.6 and 452.8 eV, yet both are less pronounced than under inert storage. Above approximately 457 eV, the order of the two traces reverses. Thus, the resonances lose intensity relative to the higher energy continuum. A change in the fraction of In sites contributing to the resonances could reduce their contrast while leaving the excitation energies of the remaining sites nearly unchanged. The peak heights alone cannot establish an oxidized fraction, particularly because self-absorption can distort TFY spectra.[32] The O K edge probes transitions from O 1s levels into unoccupied states with O 2p character. Hybridization with neighboring atoms makes the near-edge profile sensitive to oxygen coordination.[33] In the 0.04 M film, the TFY signal increases across the 535-540 eV region after ambient storage and approaches that of untreated InI (Figure 4c). The spectral shapes nevertheless differ. The untreated film has a broad maximum near 540 eV, whereas the air-exposed treated film reaches nearly its full intensity by 535 eV. Air exposure therefore enhances the lower energy side of the O K edge relative to the maximum of untreated InI. The difference is more pronounced in total electron yield (TEY), which preferentially probes the near-surface region because of the limited escape depth of the emitted electrons.[34] The untreated film exhibits a distinct maximum near 535 eV and a shoulder near 539 eV (Figure 4d). In the 0.04 M film, air exposure broadens the low-energy feature and increases the yield between 537 and 542 eV. At 535 eV the TEY of the air-exposed treated film remains below that of untreated InI, whereas above approximately 543 eV the order reverses. Such a crossover cannot arise from scaling the untreated spectrum by a constant factor. Adsorbed water, hydroxyl groups, and any retained sulfonyl groups can all contribute O 2p states in this region. The similar fluorescence yields after air exposure thus mask a difference in the near-surface oxygen environments of untreated and treated InI.

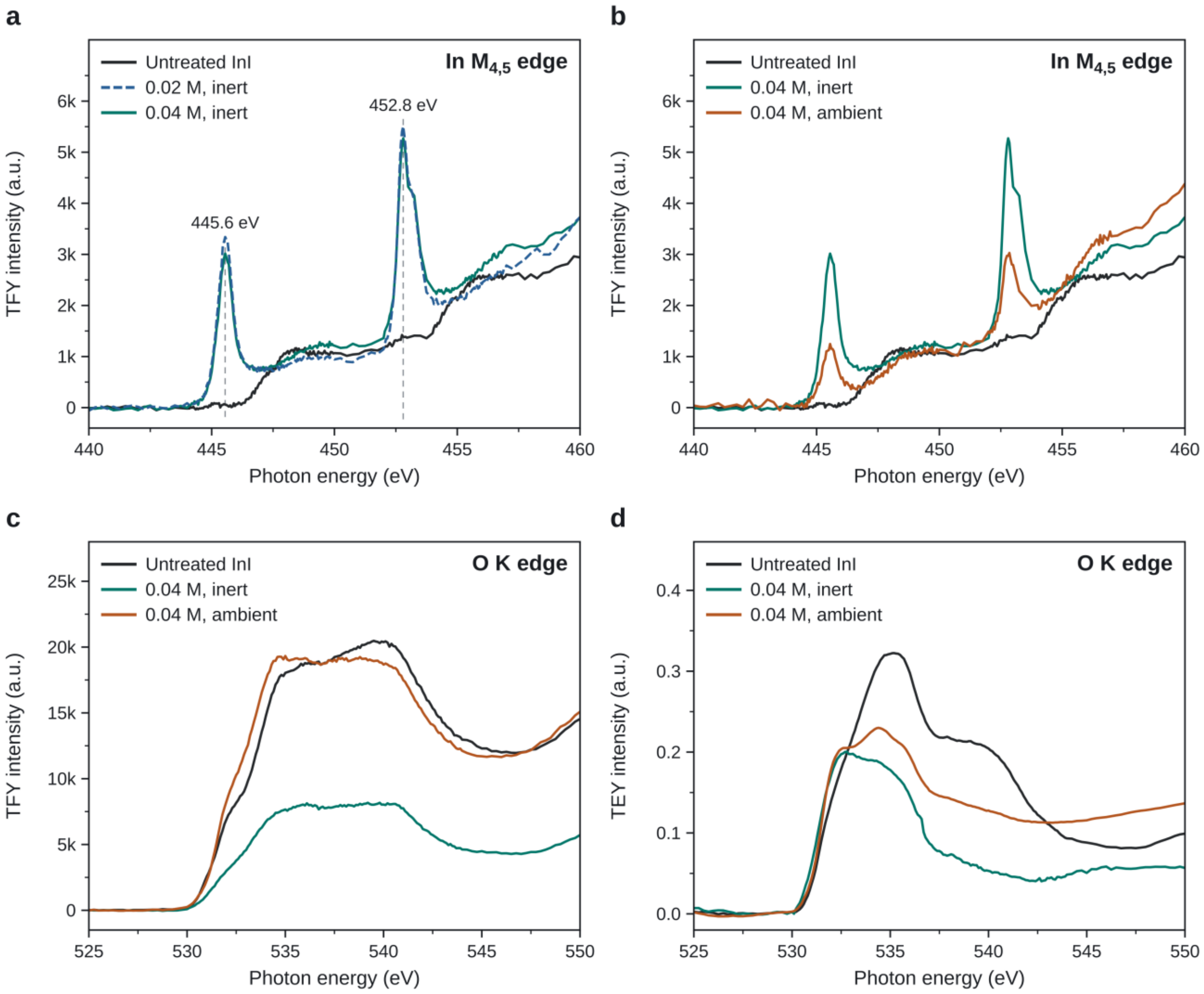

**Figure 4.** (a) In $M_{4,5}$-edge spectra of untreated InI and films treated with 0.02 or 0.04 M LiTFSI under inert storage. (b) In $M_{4,5}$-edge and (c, d) O K-edge spectra of 0.04 M-treated films stored for 5 days under inert conditions or in ambient air, with untreated InI as a reference. Detection modes were total fluorescence yield (a-c) and total electron yield (d).

Although the two LiTFSI treatments produce nearly identical In $M_{4,5}$ resonance energies (Figure 4a), the films differ markedly in photoluminescence (PL) intensity (Figure 5a). Increasing the LiTFSI concentration from 0.02 to 0.04 M strengthens the emission across the main band. The normalized spectra place all three maxima between 617 and 620 nm (Figure 5b), a spread of only about 10 meV around 2.00 eV. The enhanced emission thus lies within the same spectral region as that of untreated InI. Ohno et al. observed edge emission at 2.02 eV in orthorhombic InI at liquid-helium temperature and assigned it to free- and bound-exciton recombination on the basis of temperature-dependent spectra.[4] The proximity of our emission maximum to this energy is consistent with near-edge emission. For the 0.04 M film, a two-component fit reproduces the asymmetric emission profile with maxima near 616 and 628 nm (Figure 5c). The integrated PL intensity increases from approximately $2.2 \times 10^4$ a.u. for untreated InI to $4.4 \times 10^4$ and $1.47 \times 10^5$ a.u. after treatment at 0.02 and 0.04 M, respectively (Figure 5d). The two treatments therefore enhance the integrated emission by factors of approximately 2.0 and 6.6, respectively. The increase in intensity follows a different trend from the fitted peak positions (Figure 5e). Both components shift to shorter wavelengths at 0.02 M and then to longer wavelengths at 0.04 M. Between untreated InI and the 0.04 M film, the component centers move by only 0.7 and 2.5 nm, whereas their full widths at half-maximum increase from 19 to 30 nm and from 28 to 37 nm, respectively (Figure 5f). For the 0.04 M film, the separation between the fitted maxima (12 nm) is less than half the width of either component. The fit captures the asymmetry of the emission band, but the steady-state spectra alone cannot resolve the contributions of free and bound excitons. The 0.02 M film is particularly informative because its integrated PL doubles while each fitted width changes by only about 1 nm. Broadening alone, therefore, cannot explain the gain in intensity. The surface modification evident in the In 3d spectra (Figure 2a) suggests one possible mechanism. If treatment reduces the probability of carrier capture at nonradiative surface sites, more carriers can recombine through existing radiative channels without appreciably shifting the emission maximum. Changes in excitation absorptance and photon escape can also affect the detected signal in particulate films.[35] Determining whether the PL quantum yield increases requires normalizing the emitted photon flux to the absorbed excitation flux.

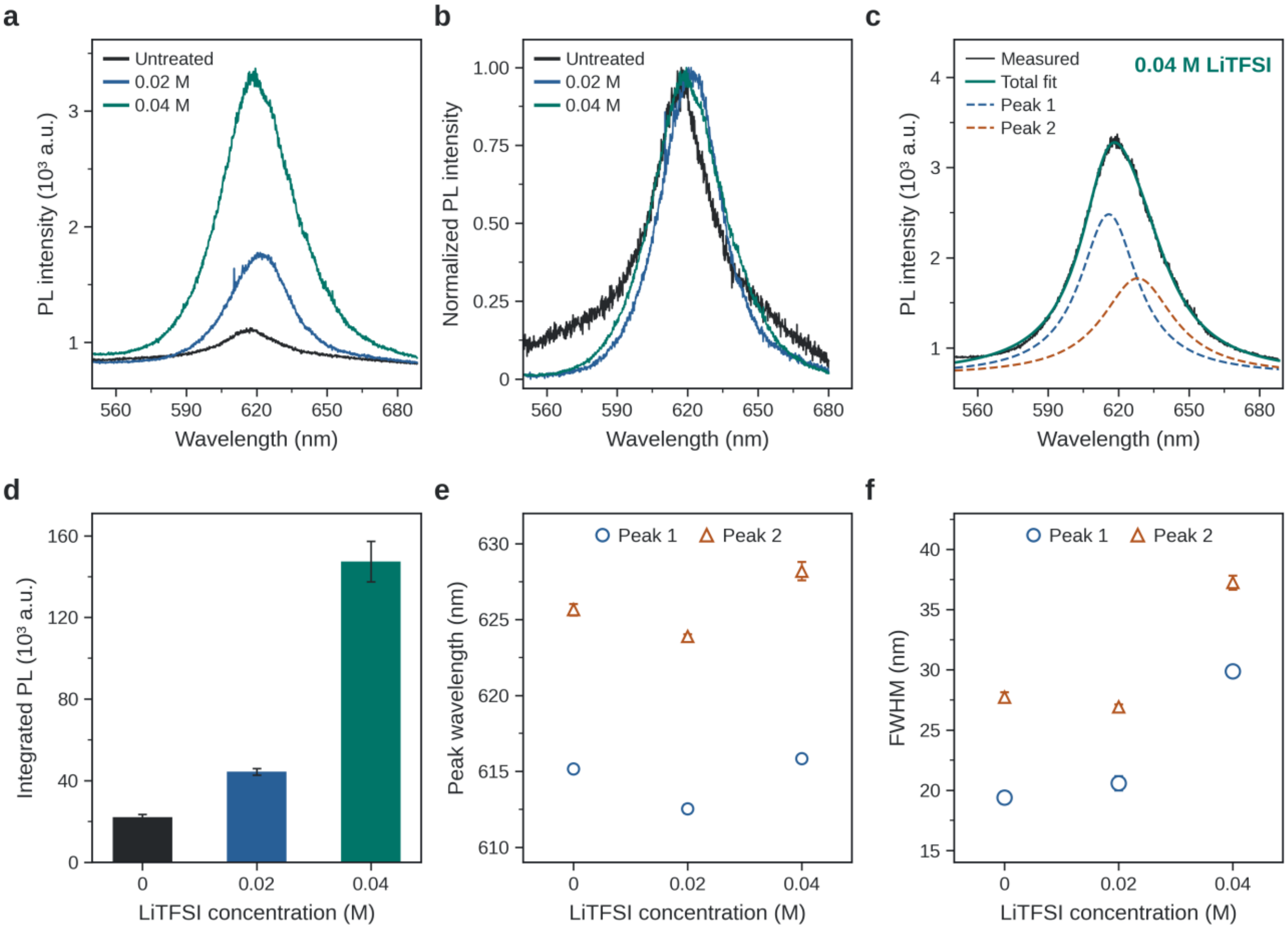

**Figure 5.** (a) PL spectra and (b) corresponding peak-normalized spectra of untreated InI and films treated with 0.02 or 0.04 M LiTFSI. (c) Two-component fit to the PL spectrum of the 0.04 M film. (d) Integrated PL intensity, (e) fitted peak wavelengths, and (f) full widths at half-maximum as a function of LiTFSI concentration. The untreated film is shown at 0 M.

The PL enhancement near 2.00 eV (Figure 5) prompted us to ask whether adsorption removes an electronic state associated with a surface vacancy. We used DFT to model LiTFSI adsorption on pristine InI(010) and on surfaces containing an iodine vacancy ($V_{\mathrm{I}}$) or an indium vacancy ($V_{\mathrm{In}}$). The ion pair represents one possible surface species consistent with the residual fluorine detected by XPS (Figure 2d). On pristine InI(010), $Li^+$ contacts a surface iodide while retaining coordination to sulfonyl oxygen atoms of $TFSI^-$ (Figure 6a). The lowest adsorption energy among the configurations examined is -0.81 eV relative to the bare slab and an isolated LiTFSI ion pair. The corresponding energies are -0.86 eV at both $V_{\mathrm{I}}$ and $V_{\mathrm{In}}$ (Figure 6b,c). The apparent stabilization of 0.05 eV at the vacancies is comparable to the changes obtained when refining the k-point sampling from $\Gamma$ to a $3 \times 3 \times 1$ mesh (Figures S4a and S5a). LiTFSI can thus bind to intact terraces without a clear energetic preference for either vacancy. Occupation of these sites could restrict access of atmospheric species to the grains and contribute to the weaker 955 $cm^{-1}$ feature after air exposure (Figure 3b). The calculations do not establish whether LiTFSI competes directly with water or oxygen for these sites. The two vacancy surfaces are more readily distinguished by their work functions (Figure 6d). For conformer a with the sulfonyl oxygen atoms directed toward the surface, adsorption raises the work function by 0.84 eV at $V_{\mathrm{I}}$ and 0.54 eV at $V_{\mathrm{In}}$. This 0.30 eV difference at equal adsorption energy is consistent with a change in the component of the interfacial dipole normal to the surface. The planar-averaged potential on pristine InI illustrates how adsorption changes the vacuum level on the exposed side of the slab (Figure S4c). A dipole layer can shift the vacuum level relative to the Fermi level without producing a comparable change in the energy separation between the valence and conduction bands.[11] A nearly rigid shift of both band edges relative to vacuum would leave the emission energy nearly unchanged, consistent with Figure 5b. All ion-pair configurations raise the calculated work function by 0.54-0.84 eV. Separating $Li^+$ and $TFSI^-$ increases the shift to 1.12 eV on pristine InI and 1.67 eV at $V_{\mathrm{I}}$ (Figure S4b). Both separated configurations have positive adsorption energies relative to the isolated ion pair (Figure S4a). The larger shifts thus carry an energetic penalty in the vacuum model. The spin-resolved density of states reveals an occupied state in the gap near -3.5 eV relative to the clean-side vacuum level when a surface iodine atom is removed (Figure 6e). This result is consistent with earlier predictions of bound iodine-vacancy states in bulk InI.[8] The state persists after adsorption, and the LiTFSI projection contributes little spectral weight at this energy. The calculations thus support electrostatic modification of the surface without removing the occupied vacancy state. Whether the vacancy captures carriers less efficiently after treatment remains an open question. Nonradiative capture also depends on electron-phonon coupling and the lattice relaxation that accompanies a change in defect charge.[36]

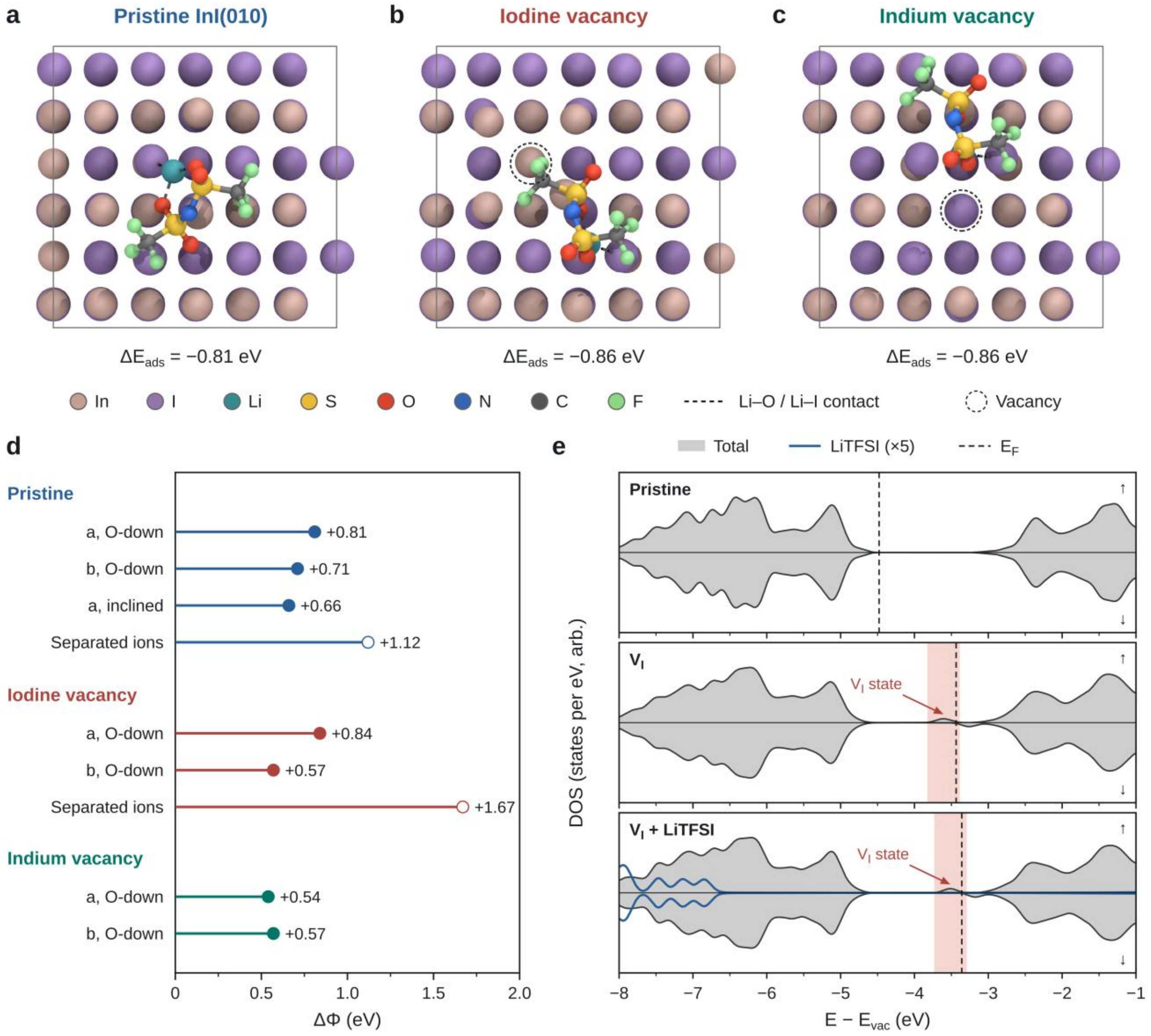

**Figure 5:** Lowest-energy LiTFSI configurations sampled on (a) pristine InI(010) and surfaces containing (b) VI or (c) VIn. (d) Work-function changes relative to each bare surface. Filled and open symbols denote ion pairs and spatially separated ions, respectively. (e) Spin-resolved densities of states for pristine InI, VI, and VI with adsorbed LiTFSI, aligned to the clean-side vacuum level. Shading highlights the occupied vacancy state.

## CONCLUSION

Postdeposition treatment with LiTFSI slows the loss of crystalline order in InI films exposed to air. After 12 days, films treated with 0.02 or 0.04 M LiTFSI retained distinct grain aggregates and the (111) and (040) reflections of orthorhombic InI. Neither reflection was resolved in untreated films. XPS detected fluorinated species on the treated films after methanol rinsing. Treatment weakened the infrared feature near 955 $cm^{-1}$, yet the In $M_{4,5}$ and O K absorption spectra changed during ambient storage. The treated films thus retained long-range order even as their local chemical environments evolved. At 0.04 M, the integrated photoluminescence was approximately 6.6 times that of untreated InI, with little change in emission energy. Calculations on InI(010) show that LiTFSI ion pairs bind favorably to intact terraces and raise the work function by 0.54-0.84 eV across the configurations examined. The occupied iodine-vacancy state persists after adsorption, leaving open how treatment affects carrier capture. By extending the time over which InI retains its crystalline structure in air, this simple solution treatment could facilitate film handling between deposition and device assembly.

## EXPERIMENTAL SECTION

**Preparation of InI Films:** Indium(I) iodide (InI, 96 mg, Sigma-Aldrich, 99.99%) was dispersed in anhydrous methanol (1 mL) in an Ar-filled glovebox. The sealed tube was sonicated for 2 h and returned to the glovebox. Soda–lime glass substrates were sequentially cleaned with acetone, isopropanol, and deionized water, dried, and preheated to 50 °C. The InI particles were resuspended by repeated pipetting immediately before drop-casting. Three to four drops of the dispersion were deposited onto each substrate and allowed to dry for 10 min.

**LiTFSI Treatment and Ambient Aging:** The as-deposited InI films were immersed for 2 h in 0.02 or 0.04 M solutions of lithium bis(trifluoromethanesulfonyl)imide (LiTFSI, Sigma-Aldrich, 99.99%) in anhydrous methanol, rinsed with anhydrous methanol, and dried at 50 °C for 15 min. All treatment steps were performed in an Ar-filled glovebox. As-deposited InI films served as untreated controls. Ambient aging was conducted under laboratory conditions.

Characterization methods and computational details are provided in the Supporting Information.

## ACKNOWLEDGEMENTS

This work was supported by the Scientific and Technological Research Council of Türkiye (TÜBİTAK, Project No. 125M042). We acknowledge SESAME for providing beamtime at the HESEB beamline (Proposal No. 20250058) and the Turkish Energy, Nuclear and Mineral Research Agency (TENMAK) for travel support. We sincerely thank İpek Balnan, Koray Soydaner, and Metehan Arı for their assistance with the XAS and XPS measurements at SESAME.